\documentclass[lettersize,journal]{IEEEtran}
\usepackage{amsmath,amsfonts}
\usepackage{algorithmic}
\usepackage{algorithm}
\usepackage{array}
\usepackage[caption=false,font=normalsize,labelfont=sf,textfont=sf]{subfig}
\usepackage{textcomp}
\usepackage{stfloats}
\usepackage{url}
\usepackage{verbatim}
\usepackage{graphicx}
\usepackage{cite}
\usepackage{booktabs,tabularx}
\usepackage{xcolor}

\begin{document}

\title{Wideband Error-Feedback Quantization Noise Shaping for Pilot-Assisted Continuous-Variable Quantum Key Distribution with Low-Resolution Digital-to-Analog Converters}
\author{Lu~Fan,
        Yunsong~Yin,
        Xuesong~Xu,
        Zhengyu~Li,
        Song~Yu,
        and~Yichen~Zhang$^{*}$%
\thanks{$^{*}$ zhangyc@bupt.edu.cn.}%
\thanks{L. Fan, Y. Yin, X. Xu, S. Yu, and Y. Zhang are with the State Key Laboratory of Information Photonics and Optical Communications, School of Electronic Engineering, Beijing University of Posts and Telecommunications, Beijing 100876, China.}%
\thanks{Z. Li is with Flipflop Computing Technologies Co., Ltd, Beijing, 100085, China.}
\thanks{Y. Zhang is with the Beijing Key Laboratory of Optical Quantum Information Network, Beijing University of Posts and Telecommunications, Beijing 100876, China.}%
}



\maketitle
\begin{abstract}
In high-speed continuous-variable quantum key distribution systems, pilot-assisted architectures are widely adopted to support receiver digital signal processing at extremely low quantum signal-to-noise ratios. 
However, multiplexing high-power pilots with weak quantum signals on a shared low-resolution digital-to-analog converter severely reduces the effective number of bits available to the quantum states, introducing substantial quantization-induced excess noise that degrades the secret key rate. 
To overcome this bottleneck, we propose and experimentally demonstrate a wideband weighted least-squares error-feedback noise shaping scheme to suppress in-band quantization noise without hardware modification. Using a finite-impulse-response feedback filter, the algorithm shapes a wide, flat suppression trough across the quantum passband at practical low oversampling ratios.
Meanwhile, the architecture preserves a unity signal transfer function, and the reshaped out-of-band noise is removed by receiver matched filtering.
In a 1 GBaud continuous-variable quantum key distribution experiment over a 52.5 km fiber link, the proposed algorithm recovers a 6.35 Mbps asymptotic secret key rate even at 4-bit resolution, where uniform quantization fails to generate keys.
At 6-bit resolution, it reduces the mean excess noise from 0.0765 to 0.0331 shot noise unit and boosts the key rate from 4.96 to 12.79 Mbps.
This work provides a low-complexity, hardware-free digital solution to relax digital-to-analog converter resolution in high-speed continuous-variable quantum key distribution transceivers.
\end{abstract}

\begin{IEEEkeywords}
Continuous-variable quantum key distribution, digital signal processing, low-resolution digital-to-analog converters, wideband quantization noise shaping.
\end{IEEEkeywords}

\section{Introduction}
Quantum key distribution (QKD) \cite{bennett2014quantum} enables two remote parties to establish cryptographic keys that are information-theoretically secure, guaranteed by the fundamental laws of quantum mechanics. 
Among various physical implementations, continuous-variable QKD (CV-QKD) \cite{grosshans2002continuous,pirandola2020advances,xu2020secure}, particularly the Gaussian-modulated coherent state (GMCS) protocol, has attracted interest owing to its natural compatibility with commercial telecom optical transceivers and its high secret key rate (SKR) potential across metropolitan distances \cite{zhang2024continuous,usenko2026continuous}.
To further increase the system repetition rate and reliably recover weak quantum states, modern CV-QKD systems widely adopt digital signal processing (DSP) techniques from classical coherent optical  communications \cite{qi2015generating,soh2015self,chen2023continuous,fan2026practical}.
Supported by the DSP workflows \cite{guo2021toward, jain2022practical,  hajomer2024continuous1,roumestan2024shaped,hajomer2026chip}, recent CV-QKD demonstrations have reached multi-gigabaud symbol rates and enabled compact, monolithically integrated silicon photonic transceivers \cite{zhang2019integrated,eriksson2019wavelength,zhang2020long,jain2022practical,tian2022experimental,wang2022sub,hajomer2024continuous1,hajomer2025experimental,wu2026high,zhang2026high}.
However, scaling toward higher baud rates and compact integration is limited by high-resolution digital-to-analog converters (DACs) due to their high cost and power consumption at gigahertz bandwidths \cite{almonacil2020performance,9075389,shu2022performance}.

Employing low-resolution DACs, however, is uniquely challenging for quantum state preparation in practical CV-QKD transmitters.
To ensure reliable synchronization, carrier recovery, and channel equalization at extremely low quantum signal-to-noise ratios (SNRs), pilot-assisted CV-QKD \cite{qi2015generating,soh2015self,laudenbach2019pilot,ren2021demonstration} architectures are widely adopted, in which high-power pilot sequences are multiplexed with weak quantum states.
When the pilot and quantum waveforms share the same DAC, its full-scale range must accommodate the stronger pilot signal, while the quantum waveform occupies only a small fraction of that range.
Consequently, under limited DAC resolution, the weak quantum signal is represented by relatively few quantization levels, leading to increased quantization distortion and preparation excess noise that degrades the SKR.

\begin{figure*}[t]
\centering
\includegraphics[width=17cm]{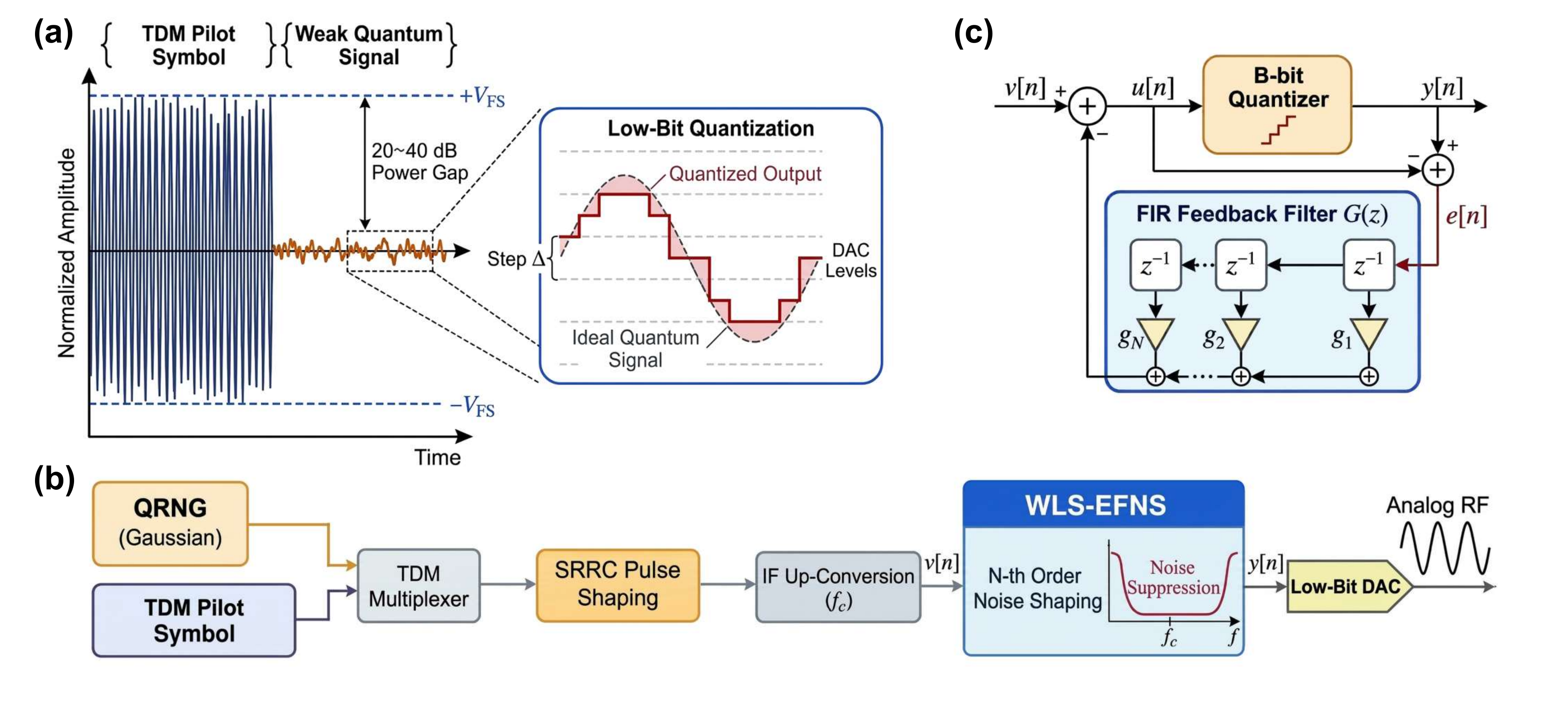}
\caption{%
(a) Time-domain waveform of a composite CV-QKD frame structure sharing the DAC full-scale voltage range $[-V_{\mathrm{FS}}, +V_{\mathrm{FS}}]$.
(b) Block diagram of the digital IF CV-QKD transmitter DSP chain.
(c) Closed-loop architecture of the $N$-th order EFNS quantizer, where the quantization error across the $B$-bit uniform quantizer is weighted by an $N$-tap causal FIR feedback filter $G(z)$.}
\label{DAC_struc}
\end{figure*}

Several approaches have been explored to mitigate DAC quantization impairments in CV-QKD, yet significant limitations remain for wideband pilot-assisted systems. 
Generating strong pilot signals through separate optical paths can decouple the pilot power from the quantum DAC range~\cite{sarmiento2025low}, but may introduce additional optical components and insertion loss. 
In general quantization models, the quantization error is often approximated as white noise distributed across the Nyquist band. 
In contrast, error-feedback noise shaping (EFNS) can redistribute quantization noise in frequency and has been investigated as a low-complexity approach in classical optical communication systems~\cite{ling2014shaping,li2018improving,pavan2017understanding,shu2022performance}.
Recently, low-order delta-sigma modulation (DSM) was introduced into CV-QKD to suppress in-band quantization noise~\cite{fan2026delta}, yet it relies on high oversampling ratios (OSRs) for narrowband suppression. 
For wideband CV-QKD operating at practical low OSRs, low-order single-notch shaping produces a narrow V-shaped notch that provides strong suppression near the notch frequency but insufficient attenuation toward the edges of a wide signal passband.
Moreover, high-order recursive DSM loops face the risk of overload instability during sudden power transitions. 

In this paper, we propose and experimentally demonstrate a wideband $N$-th-order weighted least-squares EFNS (WLS-EFNS) transmitter architecture for pilot-assisted CV-QKD with low-resolution DACs. 
By designing a finite-impulse-response (FIR) error-feedback filter under a frequency-weighted least-squares criterion, the proposed scheme shapes a wide, flat noise-suppression trough throughout the quantum signal passband at practical low OSRs while preserving a unity signal transfer function.
Moreover, the pole-free FIR feedback structure maintains low computational complexity and avoids recursive-loop instability. 
Using a continuous-mode state-preparation model, we show that receiver matched filtering rejects the out-of-band quantization noise, while the suppressed in-band residual is conservatively treated as untrusted excess noise.
Finally, direct radio-frequency (RF) spectral measurements at 5~GSa/s confirm 10--12~dB uniform noise suppression across the 1.1~GHz quantum passband. 
In a 1~GBaud CV-QKD experiment on a 52.5~km fiber link, ninth-order WLS-EFNS recovers asymptotic SKRs of 6.35 and 10.06~Mbps at 4- and 5-bit resolutions, where uniform quantization fails to generate keys. 
At 6-bit resolution, it reduces the mean excess noise from 0.0765 to 0.0331~shot noise unit (SNU) and increases the SKR from 4.96 to 12.79~Mbps, recovering 92.5\% of the 16-bit full-resolution key rate.

The structure of this paper is organized as follows. Section~II analyzes the quantization dynamic-range limitation, presents the $N$-th order WLS-EFNS filter design for wideband CV-QKD with numerical simulations, and establishes the continuous-mode preparation model. Section~III describes the experimental setup and DSP chain of the pilot-assisted local local oscillator (LLO) CV-QKD system. 
Section~IV reports the hardware RF spectral verification and the 52.5~km fiber transmission results. 
Finally, Section~V concludes the paper.

\section{Principle of Wideband WLS-EFNS CV-QKD Transmitter}

\subsection{Frame Structure and Quantization Dynamic Range Model}
Pilot-assisted CV-QKD transmitters can employ different types of reference signals in the frame structure to support receiver-side DSP. 
For example, pilot symbols (PSs) are typically time-division
multiplexed (TDM) with the Gaussian-modulated quantum symbols and used for frame synchronization and channel
equalization. 
Alternatively, a single pilot tone (PT) can be multiplexed with the quantum signal in frequency or polarization to provide a phase reference for carrier phase recovery.

In architectures where the strong reference waveform and the weak quantum waveform share the dynamic range of the same DAC, their power disparity can substantially reduce the effective quantization resolution available to the quantum signal. 
To characterize this effect, we consider a TDM pilot-assisted transmitter with pilot symbols as a representative scenario.

As illustrated in
Fig.~\ref{DAC_struc}(a), the PSs and quantum symbols are assigned to disjoint time slots and drive the same DAC operating at a sampling rate $f_s$.
Denoting the discrete-time real-valued composite waveform before quantization by $v[n]$, we write
\begin{equation}
  v[n] = 
  \begin{cases}
    v_{\mathrm{ps}}[n], & n \in \mathcal{I}_{\mathrm{ps}}, \\
    v_{\mathrm{q}}[n], & n \in \mathcal{I}_{\mathrm{q}},
  \end{cases}
  \label{eq:tdm_frame}
\end{equation}
where $\mathcal{I}_{\mathrm{ps}}$ and $\mathcal{I}_{\mathrm{q}}$
denote the disjoint sample index sets associated with the pilot and quantum segments, respectively. 
Their average powers are denoted by $P_{\mathrm{ps}} = \mathbb{E}[v_{\mathrm{ps}}^2[n]]$ and
$P_{\mathrm{q}} = \mathbb{E}[v_{\mathrm{q}}^2[n]]
= \sigma_{\mathrm{q}}^2$, where the quantum waveform is assumed to have zero mean. The PS to  quantum average power ratio is defined as
$\rho_{\mathrm{PQ}} = P_{\mathrm{ps}}/P_{\mathrm{q}}$.

Consider a standard uniform $B$-bit quantizer $Q(\cdot)$ whose full-scale input range
$[-V_{\mathrm{FS}}, +V_{\mathrm{FS}}]$ is divided into $2^B$ uniform quantization intervals.
The corresponding quantization step size is
$\Delta = 2V_{\mathrm{FS}}/2^B$.
Let $\zeta_{\mathrm{ps}}
= \max_{n \in \mathcal{I}_{\mathrm{ps}}}
v_{\mathrm{ps}}^2[n]/P_{\mathrm{ps}}$ denote the peak-to-average power ratio (PAPR) of the PS waveform,
and let $\mu_{\mathrm q}$ be a clipping factor, such that $\mu_{\mathrm q}\sigma_{\mathrm q}$ defines the amplitude margin reserved for the Gaussian quantum waveform.
The full-scale threshold is written as
\begin{equation}
  V_{\mathrm{FS}} = \max\!\left(\sqrt{\zeta_{\mathrm{ps}} P_{\mathrm{ps}}},\; \mu_{\mathrm{q}}\sigma_{\mathrm{q}}\right) = \sigma_{\mathrm{q}} \max\!\left(\sqrt{\zeta_{\mathrm{ps}} \rho_{\mathrm{PQ}}},\; \mu_{\mathrm{q}}\right).
  \label{eq:vfs_threshold}
\end{equation}
In practical CV-QKD frames where $\zeta_{\mathrm{ps}} \rho_{\mathrm{PQ}} \gg \mu_{\mathrm{q}}^2$, $V_{\mathrm{FS}}$ is dictated entirely by the strong PS peak, yielding $V_{\mathrm{FS}} = \sigma_{\mathrm{q}}\sqrt{\zeta_{\mathrm{ps}}\rho_{\mathrm{PQ}}}$.
The quantization step size then becomes
\begin{equation}
  \Delta
  = \frac{2V_{\mathrm{FS}}}{2^B}
  = \frac{
      2\sigma_{\mathrm{q}}
      \sqrt{\zeta_{\mathrm{ps}}\rho_{\mathrm{PQ}}}
    }{2^B}.
  \label{eq:quant_step}
\end{equation}
For a fixed DAC resolution, a larger $\zeta_{\mathrm{ps}}\rho_{\mathrm{PQ}}$ increases the quantization step relative to the quantum amplitude, leaving fewer quantization levels for the quantum waveform.

Under the standard additive uniform quantization model, the quantization error $e_{\mathrm{un}}[n] = Q(v[n]) - v[n]$ is uniformly distributed over $[-\Delta/2, +\Delta/2]$ with zero mean and total variance
\begin{equation}
  \sigma_e^2 = \frac{\Delta^2}{12} = \frac{\zeta_{\mathrm{ps}} \rho_{\mathrm{PQ}}}{3 \cdot 2^{2B}}\,P_{\mathrm{q}},
  \label{eq:quant_variance}
\end{equation}
which spreads evenly across the Nyquist band $[-f_s/2, +f_s/2]$ with a flat power spectral density $S_{e,\mathrm{un}}(f) = \sigma_e^2 / f_s$.

Accordingly, the broadband signal-to-quantization-noise ratio ($\mathrm{SQNR}$) of the quantum segment is obtained as
\begin{equation}
  \mathrm{SQNR}_{\mathrm{q}} = \frac{P_{\mathrm{q}}}{\sigma_e^2} = \frac{3 \cdot 2^{2B}}{\zeta_{\mathrm{ps}} \rho_{\mathrm{PQ}}},
  \label{eq:sqnr_linear}
\end{equation}
or equivalently in decibels as
\begin{equation}
  \mathrm{SQNR}_{\mathrm{q}}\,[\mathrm{dB}] = 6.02\,B + 4.77 - 10\log_{10}\zeta_{\mathrm{ps}} - 10\log_{10}\rho_{\mathrm{PQ}}.
  \label{eq:sqnr_db}
\end{equation}
Using the full-scale sinusoidal SQNR of an ideal DAC as the reference, we express this result as an equivalent number of
bits for the quantum waveform:
\begin{equation}
  \mathrm{ENOB}_{\mathrm{q}} = B + 0.5 - \frac{1}{2}\log_2(\zeta_{\mathrm{ps}} \rho_{\mathrm{PQ}}).
  \label{eq:enob_quantum}
\end{equation}
Equations~\eqref{eq:sqnr_db} and~\eqref{eq:enob_quantum} demonstrate that every $6.02~\mathrm{dB}$ increase in $\zeta_{\mathrm{p}}\rho_{\mathrm{PQ}}$ sacrifices $1~\mathrm{bit}$ of effective resolution for the quantum waveform, severely limiting the usable SQNR under low-resolution DACs.

\subsection{General $N$-th Order Error-Feedback Architecture}
To suppress in-band quantization distortion without increasing the DAC resolution, an $N$-th order WLS-EFNS module is placed at the final stage of the transmitter DSP chain, as shown in Fig.~\ref{DAC_struc}(b).
Specifically, zero-mean Gaussian symbols from a quantum random number generator (QRNG) at symbol rate $R_s$ are first time-division multiplexed with the PSs.
The composite frame sequence is then
upsampled to $f_s$ and pulse-shaped by a square-root raised-cosine (SRRC) filter with roll-off factor $\alpha$.
Digital up-conversion to the intermediate frequency (IF) $f_c$ yields the real-valued
waveform $v[n]$. The WLS-EFNS module quantizes $v[n]$ to produce the $B$-bit sequence $y[n]$ that drives the low-bit DAC.

Fig.~\ref{DAC_struc}(c) illustrates the feedback loop of the $N$-th order error-feedback quantizer.
At each sampling instant $n$, a causal $N$-tap FIR filter forms a weighted sum of the previous
$N$ quantization errors using real coefficients $\mathbf{g} = [g_1, g_2, \dots, g_N]^T$. 
This sum is subtracted from $v[n]$ to obtain the input $u[n]$ to the $B$-bit uniform quantizer $Q(\cdot)$. 
The loop equations are
\begin{equation}
  \begin{aligned}
    u[n] &= v[n] - \sum_{m=1}^{N} g_m e[n-m], \\
    y[n] &= Q(u[n]), \qquad e[n] = y[n] - u[n].
  \end{aligned}
  \label{eq:efns_time_loop}
\end{equation}
Here, $e[n]$ is the internal quantization error, whereas
$d[n] = y[n] - v[n]$ is the output residual relative to the
target waveform.

Substituting $u[n]$ from~\eqref{eq:efns_time_loop}
into $y[n] = u[n] + e[n]$ gives
\begin{equation}
  y[n] = v[n] + d[n], \qquad d[n] = e[n] - \sum_{m=1}^{N} g_m e[n-m].
  \label{eq:efns_residual_time}
\end{equation}

Strictly speaking, because $u[n]$ incorporates past errors inside the nonlinear quantizer $Q(\cdot)$, $e[n]$ is deterministically coupled to the infinite history of the input sequence $\{v[n-k]\}_{k=0}^{\infty}$. 
To make the spectral optimization and subsequent continuous-mode analysis tractable, we adopt the standard linearized additive white-noise model widely used for error-feedback quantizers~\cite{ling2014shaping,pavan2017understanding,shu2022performance}. 
Provided that the quantizer operates within its no-overload range and is driven by a rapidly varying wideband Gaussian-like waveform $v[n]$ satisfying the quantizing theorem, the internal error $e[n]$ can be modeled as a zero-mean stationary white noise process that is statistically decoupled from the input waveform $v[n]$.

Under this linearized model, taking the $z$-transform of~\eqref{eq:efns_residual_time} yields
\begin{equation}
  Y(z) = V(z) + \bigl[1 - G(z)\bigr] E(z), \qquad G(z) = \sum_{m=1}^{N} g_m z^{-m}.
  \label{eq:efns_z_domain}
\end{equation}
Thus, the signal transfer function remains unity, while the quantization error $E(z)$ is shaped by the noise transfer function $\mathrm{NTF}(z) = 1 - G(z)$.

Under the white internal error approximation $S_e(f) \approx \sigma_e^2 / f_s$, the power spectral density  (PSD) of the output residual $d[n]$ is reshaped into
\begin{equation}
  S_d(f) = \left|\mathrm{NTF}\!\left(e^{j 2\pi f / f_s}\right)\right|^2 \frac{\sigma_e^2}{f_s} = \left|1 - \sum_{m=1}^{N} g_m e^{-j 2\pi m f / f_s}\right|^2 \frac{\sigma_e^2}{f_s}.
  \label{eq:shaped_psd}
\end{equation}

Thus, the feedback coefficients determine the spectral weighting
applied to the quantization error.
The feedback signal should also be accommodated within the
quantizer's full-scale range. 
With the feedback memory initialized
to zero, a sufficient condition for avoiding overload is
\begin{equation}
  |v[n]| + \frac{\Delta}{2}\sum_{m=1}^{N}|g_m|
  \leq V_{\mathrm{FS}} \qquad \text{for all } n .
  \label{eq:efns_headroom}
\end{equation}

\subsection{Weighted Least-Squares Design of Error-Feedback Filter}
We select the feedback coefficients $\mathbf{g}$ to reduce the quantization noise power within the quantum signal passband.
For SRRC pulse shaping with symbol rate $R_s$ and roll-off factor
$\alpha$, the nominal signal bandwidth is $B_{\mathrm{q}}=(1+\alpha)R_s$.
After up-conversion to $f_c$, the positive-frequency passband is
\begin{equation}
  \mathcal{F}_{\mathrm{q}}
  = \left[f_c - \frac{B_{\mathrm{q}}}{2},\;
          f_c + \frac{B_{\mathrm{q}}}{2}\right]
  \subset \left[0,\frac{f_s}{2}\right].
  \label{eq:quantum_passband}
\end{equation}
Because the tap weights $\mathbf{g}$ are real-valued, the squared magnitude response $\left|\mathrm{NTF}\!\left(e^{j 2\pi f / f_s}\right)\right|^2$ in~\eqref{eq:shaped_psd} is symmetric in $f$, so shaping $\mathcal{F}_{\mathrm{q}}$ over $[0, f_s/2]$ equally suppresses the negative-frequency mirror band $-\mathcal{F}_{\mathrm{q}}$.

At the receiver, matched SRRC filtering attenuates spectral components outside $\mathcal{F}_{\mathrm{q}}$, so quantization noise within $\mathcal{F}_{\mathrm{q}}$
is the main concern for symbol recovery.
Under the white-error
approximation in~\eqref{eq:shaped_psd}, the residual noise PSD
is proportional to the squared magnitude of the NTF. 
We therefore
minimize a weighted integral of this quantity, assigning a larger
weight to the quantum passband and a smaller, nonzero weight to
the remaining frequencies. 
The resulting WLS cost function is
\begin{equation}
  J(\mathbf{g}) = \int_{0}^{f_s/2} W(f)\,\left|1 - \sum_{m=1}^{N} g_m e^{-j 2\pi m f / f_s}\right|^2 \mathrm{d}f,
  \label{eq:wls_cost}
\end{equation}
where the weight is constant within each band,
\begin{equation}
  W(f) =
  \begin{cases}
    w_{\mathrm{in}},  & f \in \mathcal{F}_{\mathrm{q}}, \\
    w_{\mathrm{out}}, & f \in \mathcal{F}_{\mathrm{out}},
  \end{cases}
  \qquad w_{\mathrm{in}} > w_{\mathrm{out}} > 0,
  \label{eq:wls_weight}
\end{equation}
where $\mathcal{F}_{\mathrm{out}}$ denotes all frequencies in
$[0,f_s/2]$ outside the quantum passband $\mathcal{F}_{\mathrm{q}}$.
Increasing $w_{\mathrm{in}}/w_{\mathrm{out}}$ places greater
emphasis on reducing in-band noise power, while the nonzero
out-of-band weight penalizes noise amplification outside the
quantum passband.

The filter frequency response $\sum_{m=1}^{N} g_m e^{-j 2\pi m f / f_s}$ depends linearly on the real tap weights, minimizing $J(\mathbf{g})$ in~\eqref{eq:wls_cost} is a standard linear least-squares problem that requires no iterative search.
Setting the partial derivatives $\partial J(\mathbf{g}) / \partial g_k = 0$ for $k = 1, \dots, N$ directly yields an $N \times N$ system of linear equations 
\begin{equation}
  \mathbf{\Phi}\mathbf{g}^{\star} = \mathbf{p}.
  \label{eq:wls_solution}
\end{equation}
The entries of $\mathbf{\Phi}$ and $\mathbf{p}$ are determined by the spectral weight $W(f)$. For $k,m=1,\ldots,N$, they are
\begin{equation}
  \begin{aligned}
    [\mathbf{\Phi}]_{k,m}
    &= \int_0^{f_s/2} W(f)
       \cos\!\left(\frac{2\pi(k-m)f}{f_s}\right)\,\mathrm{d}f, \\
    [\mathbf{p}]_k
    &= \int_0^{f_s/2} W(f)
       \cos\!\left(\frac{2\pi kf}{f_s}\right)\,\mathrm{d}f.
  \end{aligned}
  \label{eq:toeplitz_entries}
\end{equation}
Since $W(f)>0$ throughout $[0,f_s/2]$, $\mathbf{\Phi}$ is positive
definite and the solution is unique.
For a given design, the coefficients are computed once offline and reused for every frame. 

To quantify the benefit of noise shaping, we compare the quantization noise power within $\mathcal{F}_{\mathrm{q}}$ with and without WLS-EFNS at the same sampling rate and quantization step size.
Let $\mathrm{NTF}^{\star}(z)=1-\sum_{m=1}^{N}g_m^{\star}z^{-m}$ denote the optimized noise transfer function.
The in-band noise
suppression ratio is
\begin{equation}
  \eta_{\mathrm{NS}}
  \equiv
  \frac{\int_{\mathcal{F}_{\mathrm{q}}}
        S_{e,\mathrm{un}}(f)\,\mathrm{d}f}
       {\int_{\mathcal{F}_{\mathrm{q}}}
        S_d(f)\,\mathrm{d}f}
  \approx
  \frac{B_{\mathrm{q}}}
       {\int_{\mathcal{F}_{\mathrm{q}}}
        \left|\mathrm{NTF}^{\star}\!\left(e^{j2\pi f/f_s}\right)\right|^2
        \,\mathrm{d}f}.
  \label{eq:inband_suppression}
\end{equation}
The corresponding gain in effective in-band resolution is
$\Delta\mathrm{ENOB}_{\mathrm{NS}}=\tfrac{1}{2}\log_2\eta_{\mathrm{NS}}$ bits.

\begin{table}[t]
  \caption{System and WLS-EFNS Design Parameters}
  \label{tab:system_parameters}
  \centering
  \footnotesize
  \renewcommand{\arraystretch}{1.08}
  \begin{tabularx}{\columnwidth}{@{}X l@{}}
    \toprule
    \textbf{Parameter} & \textbf{Value} \\
    \midrule
    \multicolumn{2}{@{}l}{\textit{Waveform and quantization}} \\
    Quantum modulation & Gaussian \\
    Pilot symbols (PSs) & TDM QPSK \\
    PS-to-quantum power ratio, $10\log_{10}\rho_{\mathrm{PQ}}$
      & $20~\mathrm{dB}$ \\
    Symbol rate, $R_s$ & $1~\mathrm{GBaud}$ \\
    Sampling rate, $f_s$ & $5~\mathrm{GSa/s}$ \\
    Oversampling ratio, OSR & $5$ \\
    SRRC roll-off factor, $\alpha$ & $0.1$ \\
    Intermediate frequency, $f_c$ & $1.2~\mathrm{GHz}$ \\
    Quantum passband, $\mathcal{F}_{\mathrm{q}}$
      & $0.65$--$1.75~\mathrm{GHz}$ \\
    Quantizer resolution, $B$ & 4, 5, or 6 bits \\
    \midrule
    \multicolumn{2}{@{}l}{\textit{WLS-EFNS design parameters}} \\
    Feedback filter order, $N$          & 5, 7, or 9 \\
    In-band weight, $w_{\mathrm{in}}$   & $10^{2}$, $10^{3}$, or $10^{4}$ \\
    Out-of-band weight, $w_{\mathrm{out}}$ & 1  \\
    \bottomrule
  \end{tabularx}
\end{table}


\begin{figure}[t]
\centering
\includegraphics[width=9cm]{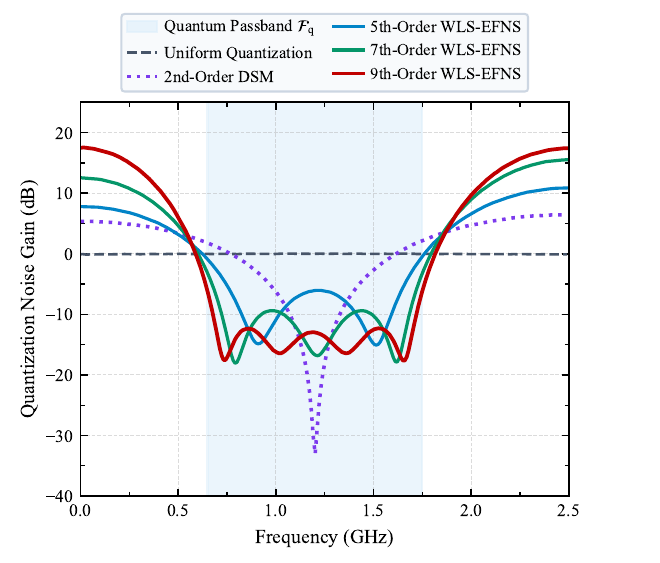}
\caption{Quantization noise gain relative to uniform quantization for second-order bandpass DSM and WLS-EFNS of orders $N=5,7,9$.
The shaded region marks the quantum passband.}
\label{fig:noise_gain}
\end{figure}

\begin{figure}[t]
\centering
\includegraphics[width=9cm]{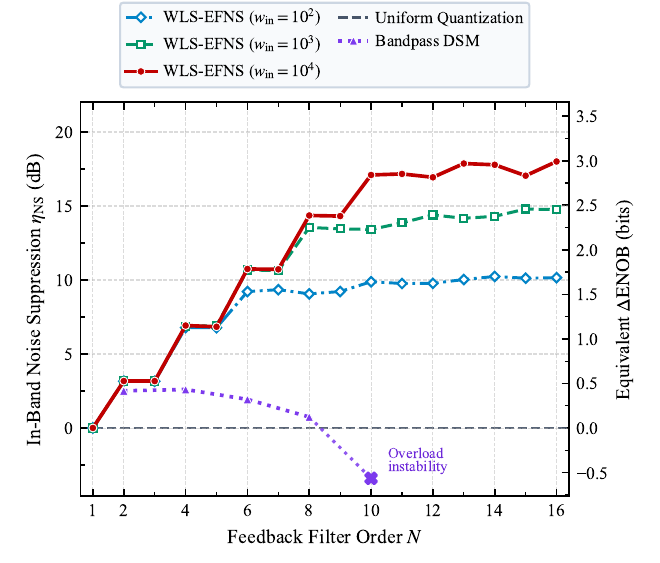}
\caption{In-band quantization noise suppression $\eta_{\mathrm{NS}}$ versus feedback filter order $N$ for WLS-EFNS with $w_{\mathrm{in}}\in\{10^{2}, 10^{3}, 10^{4}\}$ ($w_{\mathrm{out}}=1$) and cascaded bandpass DSM.
The right axis shows the equivalent in-band resolution gain in bits.}
\label{fig:order_gain}
\end{figure}

TABLE~\ref{tab:system_parameters} summarizes the waveform and filter parameters used in the following simulations and experiments for verification tests. 
Fig.~\ref{fig:noise_gain} compares the frequency-dependent quantization noise gain of second-order DSM and proposed WLS-EFNS designs of orders $N=5$, $7$, and $9$. 
Uniform quantization provides the $0$-dB reference, and the shaded region marks the quantum passband from $0.65$ to $1.75~\mathrm{GHz}$. 
The DSM exhibits the deepest notch near the center frequency $f_c$, where the noise gain falls below
$-30~\mathrm{dB}$. 
Its gain nevertheless rises above $0$~dB toward both passband edges. 
The WLS-EFNS designs show a different response, as all three maintain negative noise gain across the shaded band without relying on a single deep notch at $f_c$.
Increasing the order from five to nine lowers the gain at the band center from approximately $-6$ to $-13~\mathrm{dB}$, but also raises the out-of-band gain. 


Since the center notch depth alone does not determine residual noise across the full passband, Fig.~\ref{fig:order_gain} plots the integrated in-band suppression $10\log_{10}\eta_{\mathrm{NS}}$ and equivalent $\Delta\mathrm{ENOB}$ versus filter order $N$. For WLS-EFNS ($w_{\mathrm{out}}=1$), suppression increases with $N$ in a step-like manner. 
The curves for $w_{\mathrm{in}}\in\{10^{2}, 10^{3}, 10^{4}\}$ nearly overlap for $N\le 5$ before separating: $w_{\mathrm{in}}=10^{2}$ levels off near 10~dB, $w_{\mathrm{in}}=10^{3}$ reaches about 13.5~dB at $N=9$ and 14.8~dB at $N=16$, and $w_{\mathrm{in}}=10^{4}$ approaches 18~dB. 
We select ninth-order WLS-EFNS with $w_{\mathrm{in}}=10^{3}$ for all subsequent experiments. Although $w_{\mathrm{in}}=10^{4}$ provides higher suppression for $N\ge 10$, it strengthens out-of-band noise amplification and tightens the quantizer headroom in~(12).
Meanwhile, at $w_{\mathrm{in}}=10^{3}$, increasing $N$ from 9 to 16 adds seven taps for only 1.3~dB of extra gain. 
By contrast, second-order bandpass DSM yields only about 2.5~dB of integrated suppression despite its deep center notch, degrades beyond $N=4$, and suffers overload instability at $N=10$. 
Thus, WLS-EFNS achieves much stronger broadband suppression while maintaining high-order stability.

\subsection{Continuous-Mode State Preparation Model}
High-speed digital modulation produces continuous-time optical waveforms across multiple sampling instants, the state prepared by the WLS-EFNS transmitter should be modeled within the continuous-mode quantum optical formalism.
Let $\hat{a}(t)$ and $\hat{a}^\dagger(t)$ denote the continuous-mode field annihilation and creation operators satisfying the commutation relation $[\hat{a}(t), \hat{a}^\dagger(t')] = \delta(t - t')$.
In the $i$-th quantum symbol period of duration $T_s = 1/R_s$, ideal SRRC pulse shaping and IF up-conversion define a normalized target signal temporal-mode (TM) wavepacket $\xi_i(t)$ whose spectrum is strictly confined within the quantum passband $\mathcal{F}_{\mathrm{q}}$ and satisfies the orthonormalization condition $\int_{-\infty}^{+\infty} \xi_i^*(t)\xi_\ell(t)\,\mathrm{d}t = \delta_{i\ell}$.
The corresponding signal-TM creation operator is defined as~\cite{chen2023continuous}
\begin{equation}
  \hat{A}_{\xi_i}^\dagger = \int_{-\infty}^{+\infty} \xi_i(t)\hat{a}^\dagger(t)\,\mathrm{d}t, \qquad \left[\hat{A}_{\xi_i}, \hat{A}_{\xi_\ell}^\dagger\right] = \delta_{i\ell}.
  \label{eq:tm_operator}
\end{equation}
Without DAC quantization distortion, encoding independent Gaussian quadrature variables $x_i, p_i \sim \mathcal{N}(0, V_A)$ with $\gamma_i = (x_i + j p_i)/2$ prepares the target photon-wavepacket coherent state (PWCS) as
\begin{equation}
  \lvert\gamma_i\rangle_{\xi_i} = \hat{D}_{\xi_i}(\gamma_i)\lvert 0\rangle,
  \label{eq:target_pwcs}
\end{equation}
which obeys the eigenvalue relation $\hat{A}_{\xi_i}\lvert\gamma_i\rangle_{\xi_i} = \gamma_i\lvert\gamma_i\rangle_{\xi_i}$.
Under the generalized TM quadrature operator $\hat{X}_{\xi_i}^\theta = \hat{A}_{\xi_i}^\dagger e^{j\theta} + \hat{A}_{\xi_i} e^{-j\theta}$, the vacuum state exhibits a normalized shot noise variance of $1~\mathrm{SNU}$, while $\lvert\gamma_i\rangle_{\xi_i}$ yields mean quadratures $\langle\hat{X}_{\xi_i}^{0}\rangle = x_i$ and $\langle\hat{X}_{\xi_i}^{\pi/2}\rangle = p_i$.

\begin{figure}[t]
\centering
\includegraphics[width=9cm]{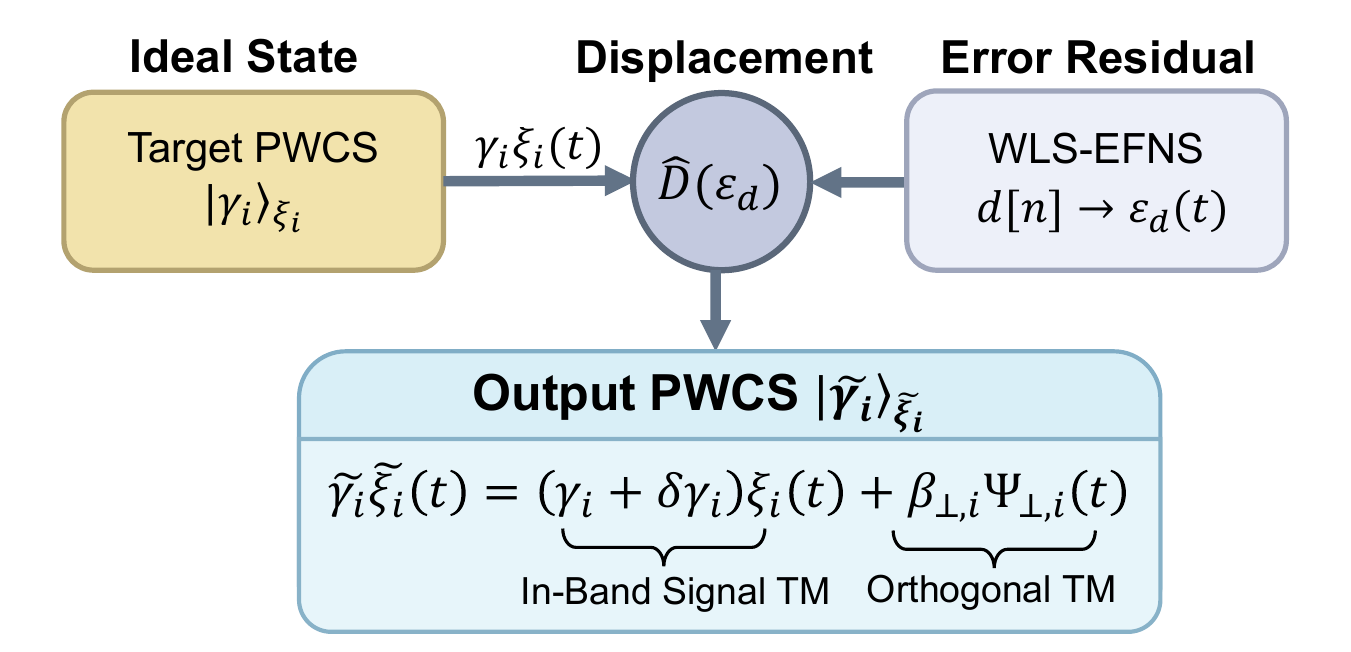}
\caption{Continuous-mode quantum state-preparation model of the WLS-EFNS transmitter.}
\label{continuous-mode}
\end{figure}

When the $B$-bit WLS-EFNS output $y[n] = v_{}[n] + d[n]$ in~\eqref{eq:efns_residual_time} drives the DAC, the unity signal transfer function preserves the target wavepacket $\gamma_i \xi_i(t)$, whereas the discrete quantization residual $d[n]$ is reconstructed into a continuous-time optical field perturbation $\varepsilon_d(t)$.
Under the linearized additive noise model established in Section~II-B, $\varepsilon_d(t)$ is decoupled from the history of the ideal modulation symbols and acts as a zero-mean additive field perturbation characterized by its second-order variance.

As illustrated in Fig.~\ref{continuous-mode}, this additive field perturbation acts on the waveform via the continuous-mode displacement operator $\hat{D}(\varepsilon_d)$, transforming $\lvert\gamma_i\rangle_{\xi_i}$ into a perturbed output PWCS $\lvert\tilde{\gamma}_i\rangle_{\tilde{\xi}_i}$ with composite wavepacket $\tilde{\gamma}_i \tilde{\xi}_i(t) = \gamma_i \xi_i(t) + \varepsilon_{d,i}(t)$.
To analyze its impact on the $i$-th symbol, we decompose $\varepsilon_{d,i}(t)$ into a component along the target signal TM $\xi_i(t)$ and a component along a normalized orthogonal TM $\Psi_{\perp,i}(t)$ satisfying $\int_{-\infty}^{+\infty} \xi_i^*(t)\Psi_{\perp,i}(t)\,\mathrm{d}t = 0$. 
Since $\xi_i(t)$ is spectrally confined to $\mathcal{F}_{\mathrm{q}}$, the quantization energy shifted by WLS-EFNS into $\mathcal{F}_{\mathrm{out}}$ has no spectral overlap with $\xi_i(t)$ and is absorbed into $\Psi_{\perp,i}(t)$.

The output wavepacket is written as
\begin{equation}
  \tilde{\gamma}_i \tilde{\xi}_i(t) = (\gamma_i + \delta\gamma_i)\,\xi_i(t) + \beta_{\perp,i}\,\Psi_{\perp,i}(t),
  \label{eq:perturbed_pwcs}
\end{equation}
where the in-band perturbation amplitude and orthogonal mode are given by the inner-product projections
\begin{equation}
  \delta\gamma_i = \int_{-\infty}^{+\infty} \xi_i^*(t)\varepsilon_{d,i}(t)\,\mathrm{d}t, \quad \beta_{\perp,i} = \int_{-\infty}^{+\infty} \Psi_{\perp,i}^*(t)\varepsilon_{d,i}(t)\,\mathrm{d}t.
  \label{eq:tm_projections}
\end{equation}

Evaluating the target signal-TM annihilation operator $\hat{A}_{\xi_i}$ on the output PWCS $\lvert\tilde{\gamma}_i\rangle_{\tilde{\xi}_i}$ using $\int_{-\infty}^{+\infty}\lvert\xi_i(t)\rvert^2\mathrm{d}t = 1$ and $\int_{-\infty}^{+\infty}\xi_i^*(t)\Psi_{\perp,i}(t)\,\mathrm{d}t = 0$ directly yields
\begin{equation}
  \hat{A}_{\xi_i}\lvert\tilde{\gamma}_i\rangle_{\tilde{\xi}_i} = \left[\int_{-\infty}^{+\infty} \xi_i^*(t)\tilde{\gamma}_i\tilde{\xi}_i(t)\,\mathrm{d}t\right]\lvert\tilde{\gamma}_i\rangle_{\tilde{\xi}_i} = (\gamma_i + \delta\gamma_i)\lvert\tilde{\gamma}_i\rangle_{\tilde{\xi}_i}.
  \label{eq:signal_tm_eigen}
\end{equation}
Equation~\eqref{eq:signal_tm_eigen} shows that when the receiver performs SNU-calibrated matched SRRC filtering to project the optical field onto $\xi_i$-TM, the orthogonal out-of-band component $\beta_{\perp,i}\Psi_{\perp,i}(t)$ integrates strictly to zero and is filtered out without disturbing the recovered quadratures.

\begin{figure*}[t]
\centering
\includegraphics[width=15cm]{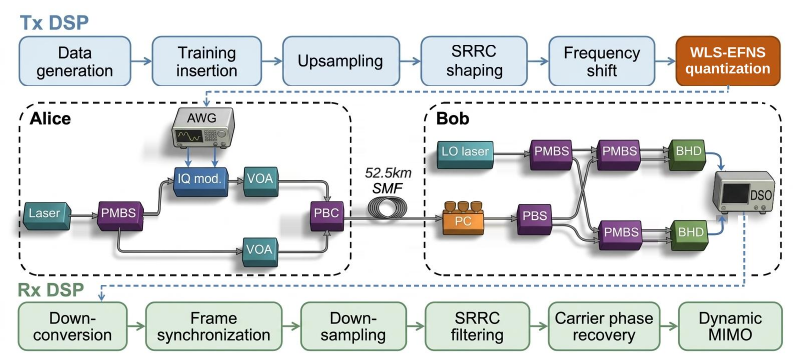}
\caption{Experimental setup and Tx/Rx DSP workflows of pilot-assisted LLO CV-QKD system over a $52.5~\mathrm{km}$ SMF link.}
\label{figure_exp_52km}
\end{figure*}

On the target signal TM, since Alice records only the ideal modulation values $(x_i, p_i)$, averaging over the zero-mean perturbation $\delta\gamma_i$ broadens the quadrature variance by $\varepsilon_{\mathrm{quant}}$, where the residual quantization variance $\varepsilon_{\mathrm{quant}} = 2\,\mathbb{E}\!\left[\lvert\delta\gamma_i\rvert^2\right]$ is suppressed by the WLS-EFNS passband trough.
To avoid additional trust assumptions on the quantizer error, $\varepsilon_{\mathrm{quant}}$ is conservatively attributed to the untrusted quantum channel controlled by Eve, combining with the intrinsic fiber channel excess noise $\varepsilon_{\mathrm{ch}}$ into the total untrusted excess noise $\varepsilon_{\mathrm{tot}} = \varepsilon_{\mathrm{ch}} + \varepsilon_{\mathrm{quant}}$.

\section{Experimental Setup}
\label{sec:experimental_setup}
Fig.~\ref{figure_exp_52km} shows the experimental setup and the DSP chain used to evaluate the proposed WLS-EFNS scheme over a $52.5~\mathrm{km}$ fiber link. 
The system employs two types of classical reference signals. 
At the transmitter (Alice), QPSK PSs are inserted into the quantum symbol stream to achieve frame synchronization and channel response estimation. 
A separate optical PT, transmitted on the orthogonal polarization, provides a phase reference for coherent reception with a local oscillator (LO) generated at Bob. 
This distinction indicates that the PSs and quantum symbols share the same DAC waveform in this experiment, whereas the optical PT is generated independently of the DAC.

The transmitter DSP chain is shown at the top of
Fig.~\ref{figure_exp_52km}. Alice first generates zero-mean Gaussian modulation
symbols at a symbol rate of $R_s$ and time-division
multiplexes them with known PSs. 
The PS power is set $20~\mathrm{dB}$ above the quantum symbol power. 
After multiplexing, the composite frame sequence is upsampled to $f_s$ and pulse-shaped by a SRRC filter with roll-off factor $\alpha$.
The resulting baseband waveform is digitally up-converted to an intermediate frequency of
$f_c$. At this symbol rate and roll-off factor,
the quantum signal has a nominal bandwidth of $1.1~\mathrm{GHz}$ and occupies the positive-frequency passband $\mathcal{F}_{\mathrm{q}}=[0.65,1.75]~\mathrm{GHz}$.
Quantization is performed as the final DSP operation before waveform playback. 
For WLS-EFNS, the composite waveform $v[n]$ is processed by the ninth-order error-feedback quantizer using $w_{\mathrm{in}}=10^3$ and $w_{\mathrm{out}}=1$. 
The feedback coefficients are computed offline for the quantum passband and applied to the complete waveform, including the PS and quantum segments. For comparison, the same waveform is also processed through a $B$-bit uniform quantizer and transmitted.
The resulting sequences are played back by the same arbitrary waveform generator
(AWG) at $5~\mathrm{GSa/s}$.

In the optical transmitter, the continuous-wave output of a narrow-linewidth (100~Hz) laser is divided by a polarization-maintaining
beam splitter (PMBS) into a signal path and a reference path.
In the signal path, the AWG output drives
an optical in-phase/quadrature (IQ) modulator to encode the waveform onto the optical carrier. 
A variable optical attenuator (VOA) is used after the modulator to attenuate the launch power. 
In the reference path, the optical field remains unmodulated, and a second VOA sets the PT power independently of the signal power. 
A polarization beam combiner (PBC) combines the modulated signal and the PT on orthogonal polarizations for transmission over $52.5~\mathrm{km}$ of standard single-mode fiber (SMF).

At the receiver (Bob), the received field passes through a polarization controller (PC) followed by a polarization beam splitter (PBS).
The PC adjusts the polarization at the PBS input, and the two PBS outputs are directed to separate coherent detection branches.
An independent narrow-linewidth laser at Bob serves as the LO. 
Its output is split into two paths by a PMBS,
and each LO field is combined with the corresponding received field. 
Two balanced homodyne detectors (BHDs) convert the optical interference signals into electrical waveforms. 
Both detector outputs are recorded by a
digital storage oscilloscope (DSO) and processed offline.

In the DSP chain, the recorded waveforms are first digitally down-converted to baseband,
and the frame boundary is identified by cross-correlation with the known PS sequence. 
After frame alignment, the signal is
downsampled and filtered by an SRRC filter matched to the transmit pulse. 
This filtering stage selects the target quantum
waveform and attenuates quantization residuals outside its passband. 
The received PT provides an estimate of the relative phase drift between Alice's laser and Bob's LO for carrier phase recovery. 
The known QPSK PSs are then used to train a dynamic
multiple-input multiple-output (MIMO) equalizer to compensate for residual channel responses.

Finally, the restored Alice's modulation data and Bob's recovered quantum symbols are used to estimate the channel parameters entering the SKR calculation.
Under asymptotic reverse reconciliation, the secret fraction per quantum symbol is $\beta I_{AB}-\chi_{BE}$\cite{grosshans2004continuous}, where $I_{AB}$ is the
Shannon mutual information between Alice and Bob, $\beta$ is the reconciliation efficiency, and $\chi_{BE}$ is the Holevo bound on Eve's information about Bob's measurement. 
To express the SKR in bits per
second, the secret fraction is multiplied by the rate of quantum symbols available for key generation,
\begin{equation}
  K = R_s(1-r_{\mathrm{ov}})
      \bigl(\beta I_{AB}-\chi_{BE}\bigr),
  \label{eq:exp_skr}
\end{equation}
where $r_{\mathrm{ov}}$ denotes the fraction of the frame occupied by the overhead sequence. 
We use $r_{\mathrm{ov}}=0.125$ and $\beta=0.96$ for both quantization schemes.

\section{Experimental Results and Discussion}
\begin{figure}[t]
\centering
\includegraphics[width=9cm]{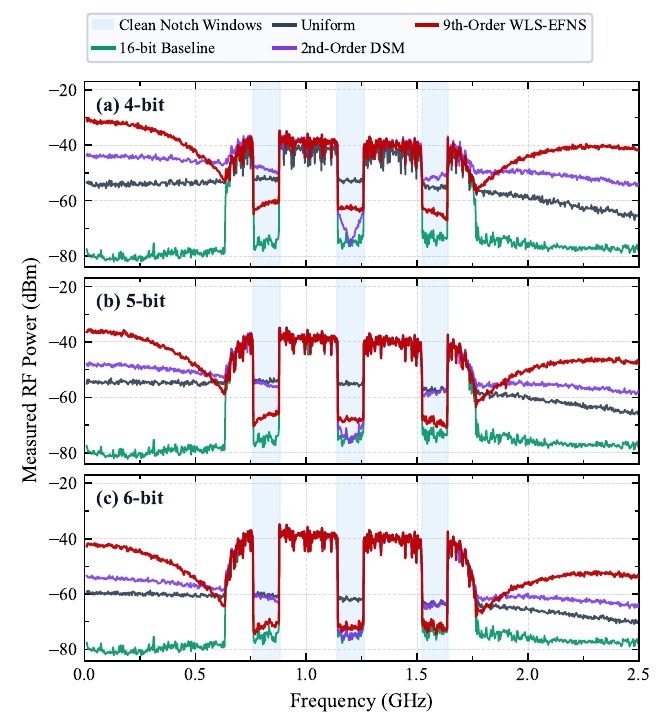}
\caption{Measured RF power spectra at the 5~GSa/s AWG output captured by an ESA under (a) 4-bit, (b) 5-bit, and (c) 6-bit DAC quantization. 
Three 120~MHz clean notch windows (shaded regions, centered at 0.82, 1.20, and 1.58~GHz) are carved within the 1.1~GHz quantum passband $\mathcal{F}_{\mathrm{q}}=[0.65,1.75]$~GHz to directly expose the in-band quantization noise floor at the band center and edges. }
\label{fig:esa}
\end{figure}

\subsection{Hardware RF Spectral Verification of Low-Bit Noise Shaping}
Before evaluating end-to-end quantum transmission over fiber, we directly characterize the transmitter quantization-noise shaping behavior in the electrical domain by connecting the 5~GSa/s AWG output to an electrical spectrum analyzer (ESA). 
To directly observe the in-band quantization noise floor without offline waveform subtraction, we generate a cyclically continuous TDM probe waveform based on the same 1~GBaud frame structure. 
Within the quantum passband $\mathcal{F}_{\mathrm{q}}=[0.65,1.75]$~GHz, three 120~MHz clean observation windows are carved symmetrically at the lower edge (0.82~GHz), band center (1.20~GHz), and upper edge (1.58~GHz). 
All quantized sequences (4-, 5-, and 6-bit) and a 16-bit full-precision reference are scaled against a fixed global full-scale threshold.

Fig.~\ref{fig:esa}(a)--(c) compare the measured RF power spectra for 4-, 5-, and 6-bit quantization. The 16-bit baseline (green) establishes the intrinsic hardware noise floor of the AWG--ESA chain, lying at approximately $-73$ to $-76$~dBm inside the three notch windows. 
Under uniform quantization (gray), the quantization error appears as a broadband noise floor across all three windows, with only a gentle frequency tilt due to the AWG zero-order-hold $\mathrm{sinc}$ response and analog roll-off. 

With the proposed ninth-order WLS-EFNS enabled (red), the in-band quantization noise is suppressed uniformly within all three observation windows simultaneously. 
Relative to uniform quantization, WLS-EFNS lowers the noise floor by roughly 10--12~dB in the entire 1.1~GHz passband at 4- and 5-bit resolutions. 
At 6-bit resolution (Fig.~\ref{fig:esa}(c)), it suppresses all three windows down to approximately $-70$ to $-73$~dBm, closely approaching the hardware baseline. 
Comparing these results with 2nd-order bandpass DSM (purple) further highlights the advantage of WLS-EFNS in wideband systems. 
Although 2nd-order bandpass DSM has recently been introduced for DAC quantization noise shaping in CV-QKD~\cite{fan2026delta}, that approach relies on a relatively high oversampling ratio so that a single narrowband notch remains wide enough relative to the signal bandwidth. 
Under our practical wideband, low-OSR operating condition, 2nd-order DSM carves a sharp V-shaped notch that approaches the 16-bit hardware floor only near the 1.20~GHz center window, while providing negligible suppression in both passband-edge windows at 0.82 and 1.58~GHz, and even slightly elevating the noise floor at 4-bit resolution. 
By distributing its spectral zeros within the full passband, WLS-EFNS achieves flat broadband suppression without requiring higher DAC sampling rates.

As expected from noise-power redistribution, WLS-EFNS produces elevated out-of-band noise shoulders below 0.65~GHz and above 1.75~GHz, whose spectral power decreases by approximately 6~dB per bit as the DAC resolution increases from 4 to 6 bits. 
This out-of-band quantization energy will be rejected by matched SRRC filtering at the receiver without penalizing the recovered quantum quadratures.

\subsection{Experimental Parameter Estimation and Asymptotic SKR }
\begin{figure}[t]
\centering
\includegraphics[width=9cm]{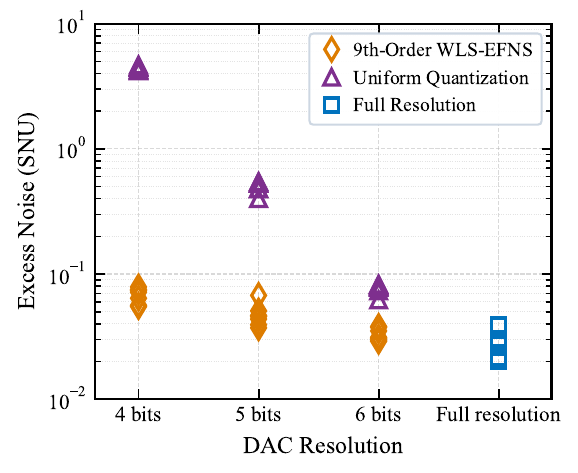}
\caption{Measured excess noise (in SNU) for $4$-, $5$-, and $6$-bit DAC resolutions under ninth-order WLS-EFNS and uniform quantization, alongside the $16$-bit full-resolution baseline.
}
\label{fig_excess_noise}
\end{figure}

Having verified the broadband in-band quantization noise suppression in the electrical domain, we evaluate the end-to-end quantum transmission performance of the pilot-assisted LLO CV-QKD system over the $52.5~\mathrm{km}$ SMF link shown in Fig.~\ref{figure_exp_52km}. 
At Alice's output, the modulation variance of the Gaussian-modulated coherent states is calibrated to $V_A = 4~\mathrm{SNU}$ across all tested waveforms. Prior to transmission, the inherent detection impairments of the trusted coherent receiver at Bob are pre-calibrated offline, yielding an effective quantum detection efficiency of $\eta_d = 0.569$ and an electrical noise variance of $v_{\mathrm{el}} = 0.066~\mathrm{SNU}$.

For channel parameter estimation and key rate evaluation, we collect $7$ consecutive data blocks of recovered quantum symbols for each of the seven transmitter configurations: 4-, 5-, and 6-bit uniform quantization, 4-, 5-, and 6-bit ninth-order WLS-EFNS ($w_{\mathrm{in}} = 10^3$, $w_{\mathrm{out}} = 1$), and the 16-bit full-resolution AWG baseline. 
Each block contains approximately $8 \times 10^6$ effective quantum symbols. 
Evaluating the covariance matrix across these blocks yields an overall channel transmittance of $T_c = 0.093$, corresponding to an optical fiber loss of approximately $10.3~\mathrm{dB}$. 

Fig.~\ref{fig_excess_noise} presents the measured channel-input-referred excess noise as a function of DAC resolution. 
The 16-bit full-resolution baseline establishes the intrinsic system excess noise floor between $0.0202$ and $0.0391~\mathrm{SNU}$ with a mean of $0.0282$. 
Under uniform quantization, the $20~\mathrm{dB}$ pilot-to-quantum power disparity severely compresses the effective quantization range available to the weak quantum payload, causing excess noise to increase as the DAC resolution decreases. 
At 6-bit resolution, uniform quantization raises the mean excess noise to $0.0765$, introducing approximately $0.048~\mathrm{SNU}$ of preparation excess noise above the full-resolution baseline. 
When the resolution is further reduced to 5 and 4 bits, the weak quantum waveform spans only a few quantization levels. 
The quantization regime induces severe amplitude compression and in-band nonlinear distortion, driving the mean excess noise up to $0.5007 $ at 5 bits and $4.4057$ at 4 bits, both far exceeding the null-key threshold.

\begin{figure}[t]
\centering
\includegraphics[width=9cm]{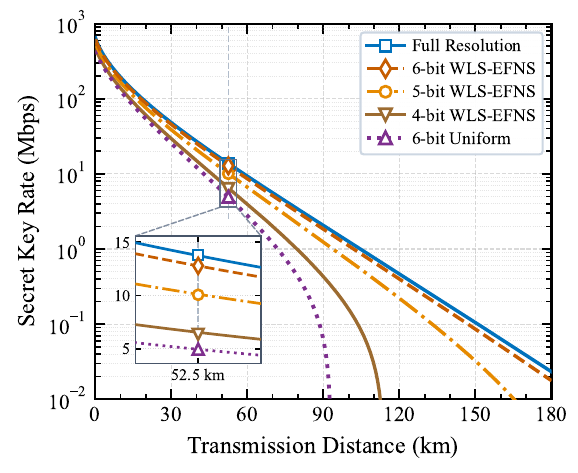}
\caption{Asymptotic secret key rate as a function of transmission distance under different DAC quantization schemes. 
Curves denote theoretical SKR derived from the experimental parameters, while hollow markers represent the practical SKR at $52.5~\mathrm{km}$. }

\label{fig_skr_distance}
\end{figure}

By contrast, enabling the proposed ninth-order WLS-EFNS consistently restores low-noise quantum state preparation across all tested resolutions. 
At 6-bit resolution, WLS-EFNS reduces the mean excess noise to $0.0331$, closely approaching the 16-bit full-resolution floor. 
At 5-bit resolution, WLS-EFNS lowers the mean excess noise by more than $90.6\%$ to $0.047$. Moreover, at 4-bit resolution, WLS-EFNS suppresses the mean excess noise by $98.5\%$ from $4.4057$ down to $0.0671$.

Based on the estimated excess noise and receiver parameters, Fig.~\ref{fig_skr_distance} evaluates the asymptotic secret key rate as a function of transmission distance for $\beta = 0.96$. 
Owing to excessive preparation noise, 4-bit and 5-bit uniform quantization fail to generate positive secret keys, while 6-bit uniform quantization reaches a maximum transmission cutoff at approximately $90~\mathrm{km}$. 
When ninth-order WLS-EFNS is applied, the 4-, 5-, and 6-bit transmitters all extend the theoretical secure transmission reach beyond that of 6-bit uniform quantization, with the 6-bit WLS-EFNS curve closely approaching the 16-bit full-resolution benchmark.

\begin{figure}[t]
\centering
\includegraphics[width=9cm]{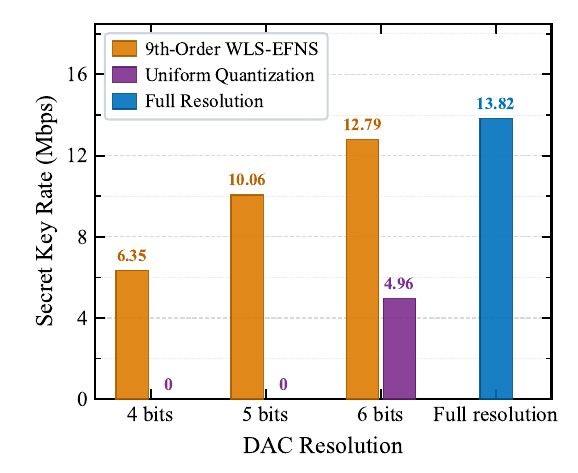}
\caption{Experimental asymptotic SKR versus DAC resolution comparing ninth-order WLS-EFNS, uniform quantization, and the $16$-bit full-resolution reference. 
}
\label{fig_skr}
\end{figure}

As highlighted in the inset of Fig.~\ref{fig_skr_distance}, Fig.~\ref{fig_skr} summarizes the measured asymptotic secret key rates at $52.5~\mathrm{km}$ across different DAC resolutions. 
Under uniform quantization, both 4-bit and 5-bit DACs fail to distill positive secret keys due to their prohibitive preparation excess noise, while 6-bit uniform quantization yields a limited SKR of $4.96~\mathrm{Mbps}$. 
With ninth-order WLS-EFNS enabled, secure key generation is successfully recovered at 4-bit and 5-bit resolutions, reaching $6.35~\mathrm{Mbps}$ and $10.06~\mathrm{Mbps}$, respectively. 
At 6-bit resolution, WLS-EFNS increases the SKR by $2.58\times$ over 6-bit uniform quantization to $12.79~\mathrm{Mbps}$, recovering $92.5\%$ of the full-resolution key rate without any hardware modification.
These results confirm that with only an offline FIR feedback filter, WLS-EFNS enables low-resolution DACs to achieve near-full-resolution key rates in wideband CV-QKD systems.

\section{Conclusion}
In this paper, we have proposed, analyzed, and experimentally demonstrated a wideband WLS-EFNS transmitter architecture to overcome the low-resolution DAC bottleneck for weak quantum signals in pilot-assisted CV-QKD systems. 
When high-power classical pilots share the same DAC full-scale range, the weak Gaussian-modulated quantum signal suffers severe effective resolution loss and preparation excess noise. 
By solving a frequency-weighted least-squares problem offline, the FIR feedback filter shapes a wide, flat noise-suppression within the entire quantum passband under practical low oversampling ratios, effectively restoring the in-band quantization precision of the quantum states. 
Compared with single-notch bandpass DSM, this wideband design avoids both passband-edge degradation and high-order overload instability. 
Continuous-mode analysis confirms that matched filtering rejects out-of-band quantization noise while treating the in-band residual as untrusted excess noise.

Numerical simulations and direct AWG spectral measurements confirm that ninth-order WLS-EFNS lowers the in-band quantization noise floor uniformly across the quantum passband. 
Experimental demonstrations in a 1~GBaud pilot-assisted LLO CV-QKD system over a 52.5~km SMF link further validate the system-level gain under 4-, 5-, and 6-bit quantization. 
Specifically, ninth-order WLS-EFNS recovers a 6.35~Mbps asymptotic SKR at 4-bit resolution, where both 4- and 5-bit uniform quantization fail to generate secret keys, and boosts the 6-bit SKR from 4.96 to 12.79~Mbps while reducing the mean excess noise from 0.0765 to 0.0331 SNU.
The proposed WLS-EFNS scheme offers a practical, hardware-free solution for relaxing DAC resolution and power-consumption requirements in high-speed, compactly integrated CV-QKD transceivers.

\section*{Acknowledgments}
This research was supported by the National Natural Science Foundation of China (U24B20135), the National Cryptologic Science Fund of China (2025NCSF02050) and the Fundamental Research Funds for the Beijing University of Posts and Telecommunications under Grant 2026TSQY07.

\bibliographystyle{IEEEtran}
\bibliography{references.bib}

\newpage

\vspace{11pt}

\vspace{11pt}

\vfill

\end{document}